\documentclass[reprint,superscriptaddress,preprintnumbers,amsmath,amssymb,aps,prd,nofootinbib,floatfix]{revtex4-2}
\usepackage{graphicx} 
\usepackage{framed}
\usepackage{afterpage}
\usepackage[OT1]{fontenc}
\usepackage[utf8]{inputenc}
\usepackage[english]{babel}
\usepackage{amsmath,amsthm,amsfonts,amssymb,amscd}
\usepackage[dvipsnames,svgnames,table]{xcolor}
\usepackage{graphicx}
\usepackage{wrapfig}
\usepackage{float}
\usepackage{commath}
\usepackage{mathrsfs}
\usepackage{braket}
\usepackage{multirow}
\usepackage[normalem]{ulem}

\begin{document}

\title{Domain Wall Scaling: Comprehensive Analysis}

\author{Julen Estonba-Loinaz}
\email{julen.estonba@ehu.eus}
\affiliation{Department of Physics, University of the Basque Country UPV/EHU, 48080 Bilbao, Spain}
\affiliation{EHU Quantum Center, University of the Basque Country UPV/EHU, Leioa, 48940 Biscay, Spain}

\author{Asier Lopez-Eiguren}
\email{asier.lopez@ehu.eus}
\affiliation{Department of Physics, University of the Basque Country UPV/EHU, 48080 Bilbao, Spain}
\affiliation{EHU Quantum Center, University of the Basque Country UPV/EHU, Leioa, 48940 Biscay, Spain}

\author{Jon Urrestilla}
\email{jon.urrestilla@ehu.eus}
\affiliation{Department of Physics, University of the Basque Country UPV/EHU, 48080 Bilbao, Spain}
\affiliation{EHU Quantum Center, University of the Basque Country UPV/EHU, Leioa, 48940 Biscay, Spain}

\date{\today}

\begin{abstract}
We study the scaling of $\mathbb{Z}_2$ domain-wall networks in radiation domination with lattice simulations on $2048^3$ grids, evolving the physical equations of motion (the ones obtained from the lagrangian density) and comparing them with the well-known Press--Ryden--Spergel (PRS) approximation. We characterize the scaling regime by requiring two key network observables, the area parameter $\mathcal{A}$, which measures the wall density, and the root-mean-square velocity $v$, to be constant. We find $\mathcal{A}=0.83\pm0.03$ and $v=0.46\pm0.01$. We measure $v$ from the ratio of kinetic to gradient energy on the walls, and show that the estimator commonly used for domain walls follows from it under the additional assumption of boosted static wall profiles; in the scaling regime this assumption is satisfied. Calibrating the velocity-dependent one-scale model with constant parameters at its fixed point gives $k=0.83\pm0.01$ and $c=0.48\pm0.08$, to our knowledge the first such calibration from simulations of the physical equations. The PRS approximation reproduces the scaling values, $\mathcal{A}=0.82\pm0.03$ and $v=0.48\pm0.01$, and reaches scaling $65\pm48$ units of conformal time earlier, but differs from the physical evolution during the transient. Vacuum initial conditions with an infrared cutoff leave $\mathcal{A}$ still decreasing, about $16\%$ above its scaling value, at the end of the simulations, showing that the time needed to reach scaling can exceed the available dynamical range.

\end{abstract}

\maketitle

\section{INTRODUCTION}
\label{I}

Topological defects are a generic prediction of many high-energy physics models, frequently arising via the Kibble--Zurek mechanism~\cite{Kibble:1976sj,Zurek:1985qw} during phase transitions associated with spontaneous symmetry breaking in the early Universe~\cite{vilenkin-shellard,mukhanov,Vachaspati_2006}. Among the various types of defects, domain walls form when the spontaneously broken symmetry is discrete (such as a $\mathbb{Z}_2$ symmetry). These two-dimensional structures act as boundaries interpolating between distinct, degenerate vacuum states. While their existence is theoretically well-motivated---appearing in scenarios ranging from extensions of the Standard Model~\cite{Chen:2020wvu,Bian:2022qbh,Mariotti:2024eoh,Vanvlasselaer:2024vmi,Pham:2024vso,Nielsen:2024aff,Lu:2025aoz,Gouttenoire:2025ofv,Borah:2025bfa,Borah:2026kfo,Meng:2026oil} to axion models~\cite{pq,axions,Hiramatsu:2012gg,Hiramatsu:2012sc,Kawasaki:2014sqa,Dine:2023qsq,Chang:2023rll,ohare2024cosmology,Lee:2025zpn,Lyu:2025jge,Hao:2025kcz,Zhao:2025hzr}---their cosmological implications must be carefully evaluated.

A key feature of the evolution of topological defect networks is the emergence of a scaling regime, in which the statistical properties of the network evolve self-similarly and the only relevant length scale is set by the cosmic time, so that the characteristic length of the network grows as $L\propto t$, in proportion to the Hubble radius. In this regime, macroscopic quantities such as the number of defects per Hubble volume and their root-mean-square (RMS) velocity remain constant. This behavior is maintained by a balance between the cosmological expansion, which stretches the defects, and energy-loss mechanisms, such as the collapse of small closed structures and the emission of radiation. Since the scaling solution is a dynamical attractor, the late-time properties of the network are independent of the details of its formation, and its cosmological consequences, such as its contribution to the energy density of the Universe or the gravitational waves it sources, are determined by a small number of scaling parameters.

Unlike cosmic strings, however, the existence of a scaling regime does not guarantee that domain walls are cosmologically harmless. Because walls possess a constant surface energy density (or tension) $\sigma$, the energy density of a scaling network decreases only as $\rho_{\rm dw}\sim\sigma/t$, more slowly than the background density, $\rho\propto t^{-2}$. Consequently, a stable network that has reached scaling will eventually dominate the energy density of the Universe, drastically altering the standard cosmological evolution. This is the well-known domain wall problem~\cite{Zeldovich:1974uw}, implying that viable cosmological models must either avoid the formation of stable domain walls or provide a mechanism for their decay before domination occurs.

The domain wall problem can be avoided if the walls are unstable. This is the case, for instance, when the discrete symmetry is only approximate: a small explicit breaking term lifts the degeneracy between the vacua, and the resulting energy difference $\Delta V$ acts as a pressure on the walls, driving the false-vacuum domains to shrink. The network collapses once this pressure becomes comparable to the tension force, $\Delta V\sim\sigma/L$, that is, when the typical curvature radius of the walls reaches $L\sim\sigma/\Delta V$. Domain walls are also unstable when they are bounded by strings, as in the string-wall networks of axion models with domain wall number $N_{\rm DW}=1$, which decay shortly after the walls form~\cite{vilenkin-shellard,Hiramatsu:2012gg,Kawasaki:2014sqa}. During the collapse, the energy stored in the walls is released into scalar radiation, such as axions in axion models, and gravitational waves~\cite{Gleiser:1998na,Hiramatsu:2010yz,Kawasaki:2011vv,Hiramatsu:2013qaa,Saikawa:2017hiv}.

Although unstable domain walls thus evade the domain wall problem, predicting their observational signatures---such as the stochastic gravitational wave background produced during their collapse---requires a precise understanding of the preceding scaling evolution~\cite{Gleiser:1998na,Hiramatsu:2010yz,Kawasaki:2011vv,Hiramatsu:2013qaa,Saikawa:2017hiv,Kitajima:2023cek,Gruber:2024pqh,Notari:2025kqq,Cyr:2025nzf,Hong:2025piv,Dunsky2024primordial,Ferreira:2024eru,Chang:2023rll,Barbini:2026edx}. The reason is that the conditions under which the network forms are generally unknown: in principle, one could simulate the specific symmetry-breaking phase transition that gives rise to the network, but its details are uncertain, and exploring all possible scenarios is impractical. Scaling overcomes this problem. Since it is an attractor of the dynamics, a network that survives long enough reaches the scaling regime regardless of how it was formed, and its subsequent collapse starts from the scaling solution. Moreover, since the network evolves self-similarly in this regime, the properties measured in simulations that start from convenient initial conditions can be extrapolated to cosmological scales. An accurate characterization of the scaling regime is thus a necessary first step towards understanding the collapse of domain wall networks and its cosmological impact.

The scaling properties of cosmological domain wall networks have been studied using both analytical models and large-scale field-theory simulations. Early analytical work established scaling solutions for domain wall evolution in expanding universes~\cite{Hindmarsh:1996xv}, while subsequent three-dimensional field-theory simulations confirmed the approach to a scaling regime and characterized the evolution of the network length scale~\cite{Garagounis_2003}. The density of a domain wall network is commonly characterized by the area parameter $\mathcal{A}$, the physical wall area per unit volume multiplied by the cosmic time, which measures the amount of wall area per Hubble volume and remains constant during scaling (see Sec.~\ref{II}). More recent numerical studies, employing increasingly large simulations and improved analysis techniques, have generally found $\mathcal{A}\simeq0.8$--$0.9$~\cite{Garagounis_2003,Leite_2011,Leite:2012vn,Martins:2016ois,Hiramatsu:2013qaa,Ferreira:2024eru,Dankovsky:2024zvs,Dankovsky:2025pjg,Cyr:2025nzf,Blasi:2025tmn}, although the most recent study, using initial conditions with suppressed infrared modes, reports a larger value, $\mathcal{A}\simeq1.2$~\cite{Dankovsky:2026kjj}. The impact of different initial conditions has also been investigated~\cite{Dankovsky:2024zvs,Heilemann:2025iwv,Dankovsky:2025pjg,Blasi:2025tmn}. The discrepancy between these values, and their dependence on the initial conditions, raise the question of whether all simulations reach the same asymptotic regime, which motivates a systematic characterization of scaling using both the area parameter and the RMS velocity.

In this work, we present a comprehensive numerical study of the scaling behavior of domain wall networks in a radiation-dominated cosmology. We focus on the joint evolution of the area parameter and the RMS velocity, using both observables to identify and characterize the scaling regime. In scaling, every dimensionless quantity describing the network must remain constant. This is the case for the area parameter, which is the ratio between the cosmic time and the characteristic length, $\mathcal{A}=t/L$, and also for the RMS velocity, which is dimensionless in natural units. Assessing their evolution together is essential, since an apparently constant area parameter or RMS velocity does not, by itself, guarantee that the network has reached scaling: one observable may appear constant, or pass through its scaling value, while the other is still evolving, and only when both are constant does the network lie at the fixed point of its evolution. We also compare two estimators of the RMS velocity and investigate the dependence of the network evolution on the initial conditions. This allows us to distinguish genuine scaling behavior from transient evolution and assess whether the available dynamical range is sufficient to establish the asymptotic regime.

A key challenge in these simulations is that the physical thickness of a domain wall remains constant, while its comoving thickness decreases as $a^{-1}$ with the expansion. Since the lattice spacing $dx$ is fixed in comoving coordinates, the number of lattice points across the wall decreases with time, and eventually the comoving wall thickness becomes smaller than $dx$. From that point on the walls can no longer be resolved by the lattice, which sets an upper limit on the time a simulation can reach and therefore restricts the accessible dynamical range. This cannot be solved simply by starting with thicker walls: walls thick enough to remain resolved at the end of the simulation would be broader than the Hubble length at early times, and the network would take a long time to form. Instead, the equations of motion can be temporarily modified at early times so that the comoving wall thickness grows before the physical evolution starts, a procedure known as core growth~\cite{Correia:2024cpk}, at the cost of reducing the time available for the physical evolution. To address this limitation, we perform simulations that evolve the physical equations of motion alongside simulations using the Press--Ryden--Spergel (PRS) algorithm~\cite{prs}, which modifies the equations to maintain a constant comoving wall thickness. The PRS prescription allows us to follow the network evolution over an extended dynamical range, while the physical simulations provide the reference against which it is validated. Together, they allow us to explore a broad set of initial correlation lengths and alternative initial conditions, examining how the initial configuration affects the approach to scaling.

We also use these simulations to calibrate the velocity-dependent one-scale (VOS) model. The evolution equations for $L$ and $v$ are obtained by averaging the equations of motion of thin, Nambu--Goto-like defects, an assumption that holds whenever the defect thickness is much smaller than the network length scale. The model was originally developed for cosmic strings~\cite{martins1996evolution} and later extended to include additional energy-loss and curvature effects~\cite{Martins:2000cs}, and the same procedure was applied to domain walls in Ref.~\cite{Avelino:2005kn}, where the network is described by constant momentum and energy-loss parameters. Strings and walls lead to equations of the same form, differing only in numerical factors set by the dimensionality of the defect. This description was further generalized in Ref.~\cite{Martins:2016ois} by allowing the momentum parameter to depend on the velocity and including additional energy-loss mechanisms. In this work we calibrate the domain wall model of Ref.~\cite{Avelino:2005kn}, with constant momentum and energy-loss parameters. By matching the fixed point of the model to the scaling values of the area parameter and the RMS velocity measured in our simulations, we determine the momentum and energy-loss parameters, characterize the scaling solution within this framework, and assess the model's ability to describe the large-scale network dynamics beyond the finite dynamical range accessible to lattice simulations.

Finally, we assess the validity of the PRS approximation for domain wall networks by comparing its predictions with those of simulations that evolve the physical equations of motion. Although similar studies have been performed for cosmic strings~\cite{Moore:2001px,Bevis:2006mj,Hindmarsh:2017qff}, to our knowledge, this is the first systematic evaluation of whether the PRS prescription reproduces the physical scaling solution of domain wall networks. Establishing the accuracy of this approximation is important because it allows us to extend the dynamical range with fewer limitations associated with the shrinking comoving wall thickness. This is particularly relevant to our future work on the post-scaling evolution and collapse of domain wall networks, for which reaching the scaling regime early enough is essential to maximize the time available to study their subsequent evolution.

\section{MODEL AND NETWORK PARAMETERS}
\label{II}
\subsection{Field dynamics}
\label{II.A}

We study the evolution of domain wall networks using a real scalar field $\phi$ governed by the Lagrangian density \cite{vilenkin-shellard}
\begin{equation}\label{lagrangian}
    \mathcal{L} = \frac{1}{2} \partial_\mu \phi \partial^\mu \phi - V(\phi),
\end{equation}
where the potential $V(\phi)$ takes the standard $\mathbb{Z}_2$-symmetric form
\begin{equation}\label{potential}
    V(\phi) = \frac{\lambda}{4}(\phi^2 - \eta^2)^2.
\end{equation}

This potential possesses two degenerate minima at $\phi = \pm \eta$, leading to the formation of domain walls separating regions in which the field occupies different vacua. Domain walls also have a thickness, and this is related to the coupling constant $\lambda$ and the vacuum expectation value $\eta$ \cite{vilenkin-shellard},
\begin{equation}\label{lodiera}
    \delta_w\sim\left(\sqrt{\lambda}\,\eta\right)^{-1}.
\end{equation}

We consider a spatially flat Friedmann--Lemaître--Robertson--Walker (FLRW) Universe, whose line element in conformal time $\tau$ and comoving coordinates $\mathbf{x}$ reads
\begin{equation}\label{metric}
    ds^2 = a^2(\tau)\left(d\tau^2 - d\mathbf{x}^2\right),
\end{equation}
where $a(\tau)$ is the scale factor, related to the cosmic time by $dt = a\,d\tau$. In the radiation era, $a\propto\tau$, so that $t = a\tau/2$. In this background, the Lagrangian density of Eq.~\eqref{lagrangian} leads to the equation of motion~\cite{mukhanov}
\begin{equation}\label{eom_phys}
    \ddot{\phi} + 2\frac{\dot{a}}{a}\dot{\phi} - \nabla^2 \phi + a^2 \lambda (\phi^2 - \eta^2)\phi = 0,
\end{equation}
where dots denote derivatives with respect to conformal time and $\nabla$ is the gradient with respect to the comoving coordinates. This equation describes the dynamics of domain wall networks and constitutes the baseline for our analysis.

In practice, however, numerical simulations based on Eq.~\eqref{eom_phys} suffer from a loss of resolution in an expanding Universe. The wall thickness of Eq.~\eqref{lodiera} is constant in physical coordinates, so in comoving coordinates it decreases as the Universe expands, until it becomes smaller than the lattice spacing and the walls can no longer be resolved. Extending the simulation to larger dynamical ranges while keeping the walls resolved requires a smaller lattice spacing and hence more lattice points for the same box size, which rapidly increases the computational cost.

To overcome this limitation, one may employ the Press--Ryden--Spergel (PRS) algorithm~\cite{prs}, which modifies the equation of motion to keep the wall thickness constant in comoving coordinates. This is achieved by introducing two parameters, $\alpha$ and $s$, in Eq.~\eqref{eom_phys}~\cite{prs}:
\begin{equation}\label{eom_prs_original}
    \ddot{\phi} + \alpha\frac{\dot{a}}{a}\dot{\phi} - \nabla^2 \phi + a^{2s} \lambda (\phi^2 - \eta^2)\phi = 0,
\end{equation}
where Eq.~\eqref{eom_phys} is recovered for $\alpha=2$ and $s=1$ (in Ref.~\cite{prs}, $\beta=2s$). Setting $s=0$ yields a constant comoving wall thickness~\cite{prs}. For simplicity, we keep $\alpha=2$ as in the physical equation of motion,
\begin{equation}\label{eom_prs}
    \ddot{\phi} + 2\frac{\dot{a}}{a}\dot{\phi} - \nabla^2 \phi + a^{2s} \lambda (\phi^2 - \eta^2)\phi = 0,
\end{equation}
so that switching between the PRS and the physical evolution only requires changing $s$ from $0$ to $1$.

This modification significantly extends the dynamical range accessible in simulations for two reasons. First, since the comoving wall thickness remains constant, the walls are resolved with the same number of lattice points throughout the simulation, so that no resolution is lost at late times. Second, the walls can be given their final comoving thickness from the start, so that no preparatory stage is needed to adjust it before the network evolves; in the physical simulations, by contrast, such a stage, which we call core growth, is required, and it occupies part of the available simulation time (see Sec.~\ref{III}). In this work, we therefore present results obtained from the physical equations of motion as our primary reference, and later compare them with PRS simulations to quantify the accuracy and limitations of the approximation (see Sec.~\ref{VI.B}).

\subsection{Network parameters}
\label{II.B}

Our central goal is to reach the scaling regime and characterize it. The main importance of scaling is that it allows the results of numerical simulations to be extrapolated to cosmological scales. Since the network evolves self-similarly, the dimensionless quantities that describe it, such as the area parameter $\mathcal{A}$, which measures the wall area per Hubble volume, and the RMS velocity, remain constant. This extrapolation is reliable because scaling is an attractor solution: once it is reached, the evolution of the network is largely insensitive to the details of the initial conditions. This is essential in numerical simulations, since the initial field configurations employed are not intended to reproduce a realistic cosmological phase transition, but rather to provide a convenient starting point for the formation of the network. Consequently, it is desirable for the simulations to reach scaling as early as possible, maximizing the dynamical range over which the scaling values can be measured.

We characterize the domain wall network through two key macroscopic observables: the area parameter and the root-mean-square velocity of the walls. These quantities provide a direct measure of the large-scale properties of the network and are sufficient to identify the onset of a scaling regime, in which both observables approach constant values \cite{hindmarsh2021approach}.

\subsubsection{Area parameter}
\label{II.B.1}

The area parameter $\mathcal{A}$ is a dimensionless measure of the domain wall density. $\mathcal{A}$ is proportional to the wall area per Hubble volume, and therefore remains constant in a scaling regime.

Following \cite{prs}, we define
\begin{equation}\label{A1}
    \mathcal{A} \equiv \frac{A}{V}\frac{1}{2\mathcal{H}},
\end{equation}
where $A$ is the comoving area of the domain walls, $\mathcal{H}=aH$ is the conformal Hubble parameter, and $V=(N\cdot dx)^3$, where $N$ is the number of grid points per spatial dimension, is the comoving simulation volume. In a radiation-dominated Universe, using conformal time $\tau$ with $a(\tau)=\frac{\tau}{\tau_{\rm end}}$ (where $\tau_{\rm end}$ is the end time of the simulation), this expression can be rewritten as
\begin{equation}\label{A2}
    \mathcal{A} = \frac{A\tau}{2V}.
\end{equation}

The comoving wall area $A$ is estimated directly from the lattice by identifying links between neighboring grid points where the scalar field changes sign, indicating the presence of a domain wall. Each such link corresponds to a local intersection of the wall with the lattice. The total area is then computed as \cite{prs}
\begin{equation}\label{A3}
    A = \Delta A \sum_{\text{links}} \delta_\pm \,
    \frac{|\nabla \phi|}{|\partial_x\phi| + |\partial_y\phi| + |\partial_z\phi|},
\end{equation}
where $\Delta A = (dx)^2$ is the area of a lattice face, $\delta_\pm$ equals 1 when a sign change is detected and 0 otherwise, and $\partial_i\phi$ denotes spatial derivatives of the field.

The weighting factor in Eq.~\eqref{A3}, given by the sum of the absolute values of the directional derivatives, corresponds to the projection of the wall normal onto the coordinate axes, effectively providing the average number of links per unit area for a surface with that orientation. It accounts for the orientation of the wall relative to the lattice. A domain wall intersecting the grid at an arbitrary angle will typically cross multiple links, and simply counting sign changes would overestimate its area. This ensures that the estimator yields an unbiased measurement of the true geometric area \cite{prs}.

\subsubsection{RMS velocity}
\label{II.B.2}

The RMS velocity of the network provides complementary information about
its dynamical state. We define it as the energy-weighted average, which is the quantity entering the VOS model. To extract it from the
field we use the average velocity field estimator (AVFE), which is our main estimator, and then show that the estimator commonly used in the
literature for domain walls \cite{Oliveira:2004he,Leite_2011,Correia:2017aqf} is the equivalent of the AVFE with one additional approximation.

\paragraph{AVFE.}
Estimators of the RMS velocity based on the ratio between the kinetic and gradient energies of the field have been used in field-theory simulations of local strings~\cite{Hindmarsh:2008dw}, global strings~\cite{hindmarsh2021approach}, local monopoles~\cite{Hindmarsh:2025vxh} and global monopoles~\cite{Lopez-Eiguren:2016jsy,Asier}. The underlying idea is that a moving defect carries kinetic energy in proportion to its velocity, so that the velocity can be inferred from the energies of the field. For domain walls, this estimator takes its simplest form, as we show below.

We consider the weighted total energy
\begin{equation}
    E^w=E_\pi^w+E_\nabla^w+E_V^w,
\end{equation}
whose components are the weighted kinetic, gradient and potential energies,
\begin{align}
    E_\pi^w&=\frac12\int d^3x\,\pi^2\,\mathcal{W}(\phi),\\
    E_\nabla^w&=\frac12\int d^3x\,(\nabla\phi)^2\,\mathcal{W}(\phi),\\
    E_V^w&=\int d^3x\,V(\phi)\,\mathcal{W}(\phi),
\end{align}
where $\pi\equiv\dot{\phi}$ and $\mathcal{W}(\phi)$ is a weight function that peaks near $\phi=0$ and vanishes at $|\phi|=\eta$, so that it selects the walls.

To evaluate these weighted energies, consider a locally planar wall moving with velocity $v$ along its normal $\hat z$. If the wall moves as a rigid, Lorentz-contracted profile,
\begin{equation}
    \phi(z,\tau)=\phi_s(z_s),\qquad z_s=\gamma(z-v\tau),
\end{equation}
where $\gamma=(1-v^2)^{-1/2}$ and the subscript $s$ denotes quantities in the rest frame of the wall. By the chain rule,
\begin{equation}
    \pi=-\gamma v\,\phi_s',\qquad
    \partial_z\phi=\gamma\,\phi_s',
    \label{AVFE_pi}
\end{equation}
and $\partial_x\phi=\partial_y\phi=0$, where the prime denotes the derivative with respect to $z_s$. Hence $\nabla\phi=\partial_z\phi\,\hat z$, and per unit area of the wall the volume integrals reduce to integrals over $z$, with $dz=dz_s/\gamma$.

The weighted kinetic and gradient energies per unit area are then
\begin{align}
    E_\pi^w&=\frac12\int\frac{dz_s}{\gamma}\,\gamma^2v^2(\phi_s')^2\,\mathcal{W}(\phi_s)\nonumber\\
    &=\frac{\gamma v^2}{2}\int dz_s\,(\phi_s')^2\,\mathcal{W}(\phi_s),\\
    E_\nabla^w&=\frac12\int\frac{dz_s}{\gamma}\,\gamma^2(\phi_s')^2\,\mathcal{W}(\phi_s)\nonumber\\
    &=\frac{\gamma}{2}\int dz_s\,(\phi_s')^2\,\mathcal{W}(\phi_s).
\end{align}

Since we are interested in the motion of the walls, and not in the scalar radiation that propagates through the vacua, a convenient choice of weight function is the potential itself, which vanishes in the vacua and peaks at the wall cores. This restricts the energies to the walls without having to identify them explicitly.

The AVFE is then constructed from the ratio of the weighted kinetic and gradient energies,
\begin{equation}
    v_{\rm AVFE}^2=\frac{E_\pi^w}{E_\nabla^w}.
    \label{AVFE}
\end{equation}

\paragraph{Static-profile approximation.}
In simulations of domain walls~\cite{Oliveira:2004he,Leite_2011,Correia:2017aqf}, the velocity is instead estimated from the ratio between the kinetic and potential energies of the walls, which is interpreted as $(\gamma v)^2$; the RMS velocity is then obtained as $v=\gamma v/\sqrt{1+(\gamma v)^2}$.

To go from the AVFE to this estimator, we additionally assume that $\phi_s$ is the static wall solution. Neglecting the expansion across the wall, the static field obeys Eq.~\eqref{eom_phys} without time derivatives, $\phi_s''=dV/d\phi$. Multiplying by $\phi_s'$, both sides become total derivatives,
\begin{equation}
    \frac{d}{dz_s}\Big[\tfrac12(\phi_s')^2-V(\phi_s)\Big]=0.
\end{equation}
The bracket is therefore constant across the wall, and since $\phi_s'=0$ and $V=0$ in the vacua far from the wall, the constant of the integral vanishes:
\begin{equation}
    \tfrac12(\phi_s')^2=V(\phi_s).
    \label{eq:first_integral}
\end{equation}
In the rest frame of a static wall, the gradient and potential energy densities are therefore equal at every point. In the moving wall, however, $\phi_s'$ appears both in the time derivative and in the spatial derivative of the field, Eq.~\eqref{AVFE_pi}, so that it can be written in two ways,
\begin{equation}
    \phi_s'=-\frac{\pi}{\gamma v}=\frac{\partial_z\phi}{\gamma}.
\end{equation}
Substituting this into Eq.~\eqref{eq:first_integral}, the single relation of the rest frame becomes two relations in the moving frame, one for the kinetic and one for the gradient energy density,
\begin{equation}
    \tfrac12\pi^2=(\gamma v)^2\,V,\qquad
    \tfrac12(\nabla\phi)^2=\gamma^2\,V .
    \label{eq:boosted_energies}
\end{equation}
Taking the ratio of the first relation to $V$ yields the local estimator used in the literature,
\begin{equation}
    (\gamma v)^2=\frac{\pi^2}{2V(\phi)},
    \label{eq:local_velocity_estimator}
\end{equation}
while subtracting the two relations and using $\gamma^2(1-v^2)=1$ eliminates the velocity altogether,
\begin{equation}
    \tfrac12(\nabla\phi)^2-\tfrac12\pi^2=V(\phi).
    \label{eq:virial}
\end{equation}
Eq.~\eqref{eq:virial} is the boosted form of Eq.~\eqref{eq:first_integral}, and it is independent of $v$. It therefore holds at every point of every wall, whatever their velocities, and multiplying it by the weight $\mathcal{W}(\phi)$ and integrating over the volume gives
\begin{equation}
    E_\nabla^w=E_\pi^w+E_V^w .
    \label{eq:virial_weighted}
\end{equation}
Substituting this into the denominator of Eq.~\eqref{AVFE} and dividing both the numerator and the denominator by $E_V^w$,
\begin{equation}
    v_{\rm V}^2=\frac{E_\pi^w}{E_\pi^w+E_V^w}=\frac{X}{1+X},
    \label{v}
\end{equation}
with
\begin{equation}
    X\equiv\frac{E_\pi^w}{E_V^w}.
    \label{X}
\end{equation}
By Eq.~\eqref{eq:local_velocity_estimator}, $X$ is the weighted average of $(\gamma v)^2$, which is the estimator used in Refs.~\cite{Leite_2011,Correia:2017aqf}, and Eq.~\eqref{v} is the conversion from $\gamma v$ to $v$ quoted above.

\paragraph{Comparison.}
Both estimators therefore measure the RMS velocity, and they
differ only through the validity of Eq.~\eqref{eq:virial_weighted}. Defining the ratio
\begin{equation}
    \delta\equiv\frac{E_\pi^w+E_V^w}{E_\nabla^w},
    \label{eq:delta}
\end{equation}
Eqs.~\eqref{AVFE} and~\eqref{v} give
\begin{equation}
    v_{\rm V}^2=\frac{v_{\rm AVFE}^2}{\delta}.
    \label{eq:vV_vAVFE}
\end{equation}
For walls that move as boosted static profiles $\delta=1$, and the two
estimators coincide. A value $\delta>1$ means that the kinetic and
potential energy on the walls exceed their gradient energy, as happens for
oscillations of the field that do not correspond to a rigid translation of
the walls, such as excitations of the wall profile and scalar radiation;
in that case $v_{\rm V}<v_{\rm AVFE}$. Wall curvature and lattice
discretization also contribute to $\delta\neq1$. The AVFE only requires the
walls to move as rigid profiles, while $v_{\rm V}$ in addition requires
the profile to be the static solution. We therefore adopt the AVFE as our
main estimator of the RMS velocity, and use $v_{\rm V}$ and $\delta$ as
diagnostics of the structure of the walls (Sec.~\ref{IV.B}). Note also
that $v_{\rm V}<1$ by construction, whereas $v_{\rm AVFE}$ exceeds unity
whenever the kinetic energy on the walls is larger than their gradient
energy. This only happens before the field has organized into walls, when
neither quantity can be interpreted as a wall velocity.

Together, $\mathcal{A}$
and $v$ provide a macroscopic characterization of the
network, allowing a direct comparison between the numerical
simulations and analytical models.

\section{SIMULATION SETUP}
\label{III}

We solve the discretized version of Eq.~\eqref{eom_prs} for the scalar field $\phi$ on a three-dimensional lattice with periodic boundary conditions, with $s=1$ for the physical evolution and $s=0$ for the PRS prescription. The lattice has $N$ points per dimension and lattice spacing $dx$, so that the comoving size of the box is
\begin{equation}\label{L}
    L = N\,dx .
\end{equation}
All simulations use $N=2048$, $dx=0.5$, therefore $L=1024$, and $\lambda=\eta=1$. Time evolution is performed with a staggered leapfrog scheme, which is second-order accurate and symplectic, with time step $d\tau=0.1$, satisfying the Courant--Friedrichs--Lewy stability condition~\cite{courant1928}. Spatial derivatives are computed with second-order finite differences. The simulations are implemented using the \texttt{LATfield2} library~\cite{Daverio:2015ryl}, which enables efficient parallel computation on large three-dimensional lattices.

The duration of the simulations is limited by the light-crossing time of the box, since signals emitted in opposite directions from any point of the lattice eventually meet again through the periodic boundaries, and the boundary conditions could then affect the results. We follow the evolution up to $\tau_{\rm end}=600$, and normalize the scale factor as $a=\tau/\tau_{\rm end}$.
The simulations performed are summarized in Table~\ref{tab:simulation_summary}. They differ in the evolution ($s$), the initial correlation length $l_\phi$ (Sec.~\ref{III.A}), the number of independent realizations, and the times $\tau_{\rm dif}$ and $\tau_{\rm cg}$, which mark the end of the diffusion and core growth stages described in Secs.~\ref{III.B} and~\ref{III.C}.

\begin{table}[t]
    \centering
    \caption{Summary of the numerical simulations presented in this work.
    Here, $s$ controls the evolution of the wall thickness, and $l_\phi$ is
    the initial correlation length; ``cutoff'' denotes the vacuum initial
    conditions of Eq.~\eqref{cutoff_ic}. The columns ``seeds'' and ``runs''
    give the range of independent realizations per correlation length and
    the total number of simulation runs, respectively. The times
    $\tau_{\rm dif}$ and $\tau_{\rm cg}$ mark the end of the diffusion and
    core growth stages respectively (Secs.~\ref{III.B} and~\ref{III.C}).}
    \label{tab:simulation_summary}
    \renewcommand{\arraystretch}{1.25}
    \begin{tabular*}{\linewidth}{@{\extracolsep{\fill}}cccccc}
        \hline
        $s$ & $l_\phi$ & seeds & runs & $\tau_{\rm dif}$ & $\tau_{\rm cg}$ \\
        \hline
        \multirow{3}{*}{1}
        & $5,10,15,20,30,40$ & 8--10 & 56 & 25 & 122 \\
        & $5,15,30$          & 2--5  & 10 & 10 & 77  \\
        & $5,15,30$          & 5--9  & 21 & 50 & 173 \\
        \hline
        \multirow{2}{*}{0}
        & $5,10,15,20,30,40$ & 6--9  & 46 & 25 & --  \\
        & cutoff             & 5     & 5  & -- & --  \\
        \hline
    \end{tabular*}
\end{table}

\subsection{Initial conditions}
\label{III.A}

Initial field configurations are generated as Gaussian random fields in Fourier space with power spectrum
\begin{equation}
    P_\phi(k) = A \left[1 + (k l_\phi)^2 \right]^{-1},
\end{equation}
where $l_\phi$ is the initial correlation length in comoving coordinates. The normalization constant $A$ is chosen such that $\langle \phi^2 \rangle = \eta^2$~\cite{hindmarsh2021approach}. The conjugate momentum is initially set to zero, $\pi = \dot{\phi} = 0$. After performing an inverse Fourier transform, the field exhibits spatial correlations characterized by the scale $l_\phi$.

\subsection{Diffusion stage}
\label{III.B}

The random initial configurations contain significant short-wavelength fluctuations, resulting in an excess of gradient energy. Since our goal is to reach scaling as early as possible, and not to characterize the approach to scaling from arbitrary initial states, we introduce a diffusion stage to damp these modes. During this stage, the second-order time derivative is neglected, resulting in a diffusion-like equation,
\begin{equation}\label{eom_dif}
2\frac{\dot{a}}{a}\dot{\phi} - \nabla^2 \phi + a^{2s}\lambda(\phi^2-\eta^2)\phi = 0.
\end{equation}
This dissipative evolution smooths the field configuration and allows it to relax towards the vacuum manifold. The diffusion stage is maintained until a conformal time $\tau_{\rm dif}$, after which the full equations of motion are restored. We perform simulations for various values of $\tau_{\rm dif}$, which are discussed in Sec.~\ref{IV}.

\subsection{Core growth}
\label{III.C}
In the physical simulations ($s=1$), the comoving wall thickness decreases as $a^{-1}$, and the walls must remain resolved until $\tau_{\rm end}$. As discussed in Sec.~\ref{I}, starting from walls that are thick enough is not viable, so we introduce a core growth stage after the diffusion period~\cite{Correia:2024cpk}. During the diffusion stage, the walls start with the same comoving thickness that they reach at the end of the simulation, which makes it easier to apply diffusion and reach scaling. Between $\tau_{\rm dif}$ and $\tau_{\rm cg}$ we set $s=-1$ in Eq.~\eqref{eom_prs}, so that the comoving wall thickness grows as $a$, and at $\tau_{\rm cg}$ the physical equations of motion ($s=1$) are restored. The network configuration at $\tau_{\rm cg}$ is taken as the initial condition for the physical evolution. The core growth stage is therefore a temporary modification that prepares a suitably resolved network, but the evolution before $\tau_{\rm cg}$ is not physical.

This is the main practical advantage of the PRS prescription ($s=0$), in which the comoving wall thickness is constant throughout the simulation, and no core growth stage is needed. The full equations of motion then start at $\tau_{\rm dif}=25$ instead of $\tau_{\rm cg}=122$, so that the PRS simulations follow the evolution of the network for about $100$ additional units of conformal time, almost $20\%$ of the total. 

\section{SCALING OBSERVABLE RESULTS}
\label{IV}

In this section we present the results for the scaling observables
introduced in Sec.~\ref{II.B}, namely the area parameter and the RMS
velocity, and study their dependence on the initial correlation length
$l_\phi$. Unless stated otherwise, all simulations use the physical
equations of motion ($s=1$) with $\tau_{\rm dif}=25$,
$\tau_{\rm cg}=122$ and $\lambda=1$.

For each value of $l_\phi$ we perform $n_r$ independent realizations
($n_r=8$--$10$), which differ only in the random seed used to generate
the initial conditions. At every output time, each observable is averaged over the realizations, and the shaded bands of the individual curves in Figs.~\ref{Alp} and~\ref{Vlp} show the standard error of the mean, $\sigma/\sqrt{n_r}$, where
\begin{equation}
    \sigma^2=\frac{1}{n_r-1}\sum_{i=1}^{n_r}\left(x_i-\bar{x}\right)^2
\end{equation}
is the sample variance over realizations. The curve averaged over $l_\phi$ is the mean of the six individual curves, and its band is the standard deviation of these curves, computed in the same way with $n_r$ replaced by the number of correlation lengths. For visual clarity, both the curves and their bands are smoothed with a centered moving average over nine consecutive output times. This only removes small time-to-time fluctuations; all quoted values are computed from the unsmoothed data.

\subsection{Area parameter}
\label{IV.A}

\begin{figure}[t]
    \centering
    \includegraphics[width=\columnwidth]{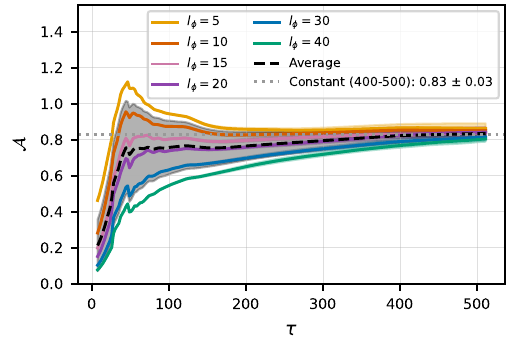}
    \caption{Area parameter $\mathcal{A}$ for different initial
    correlation lengths $l_\phi$, averaged over independent
    realizations. Shaded regions show the standard error of the mean.
    The dashed line is the average over $l_\phi$, with its band given by
    the standard deviation over $l_\phi$, and the dotted line its
    asymptotic value.}
    \label{Alp}
\end{figure}

Figure~\ref{Alp} shows that the value of the area parameter at the end
of the diffusion stage depends strongly on the initial correlation
length. Smaller values of $l_\phi$ lead to a higher initial wall
density and hence larger values of $\mathcal{A}$, while larger
correlation lengths yield lower initial densities. For the smallest
correlation lengths, the area parameter initially exceeds its scaling
value, whereas for the largest ones it remains below it.

Despite these large initial differences, all curves approach a common
value at late times. The convergence is not complete within our
simulation time: in the interval $400<\tau\le500$ a residual dependence
on $l_\phi$ of a few percent remains, with values of $\mathcal{A}$ from $0.87$ to $0.79$.
This spread is larger than the statistical error of each curve, and we
include it in the quoted uncertainty. The memory of the initial
conditions is therefore strongly suppressed, and the late-time evolution
is governed by an attractor scaling solution. Among the cases considered, simulations with $l_\phi=15$ and $20$ reach scaling fastest, and lie closest to the $l_\phi$-averaged values at late times. They therefore provide an optimal reference for subsequent analyses.

The approach of $\mathcal{A}$ to a constant value constitutes the first
indication of scaling. Combining all simulations, we obtain a scaling
value
\begin{equation}\label{A_fis}
    \mathcal{A} = 0.83 \pm 0.03.
\end{equation}
The central value is the time average of the $l_\phi$-averaged curve over
$400<\tau\le500$. Following Ref.~\cite{hindmarsh2021approach}, its
uncertainty is the sample standard deviation of the six single-$l_\phi$
time averages over the same window, rather than the quadrature
combination of their standard errors: the latter only accounts for the
statistical scatter between realizations, and is significantly smaller
than the residual dependence on $l_\phi$ described above, which therefore
dominates the quoted uncertainty. This value is
in agreement with previous results \cite{Garagounis_2003,Hiramatsu:2010yz,Kawasaki:2011vv,Hiramatsu:2013qaa,Blasi:2025tmn}, with a comparable or smaller uncertainty.

\subsection{Velocity estimators}
\label{IV.B}

\begin{figure}[t]
    \centering
    \includegraphics[width=\columnwidth]{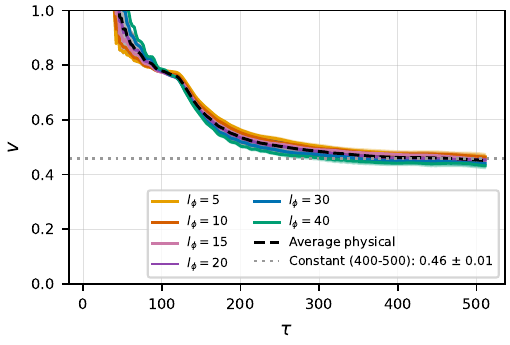}
    \caption{RMS velocity $v$, measured with the AVFE,
    Eq.~\eqref{AVFE}, for different initial correlation lengths
    $l_\phi$. The shaded regions represent the standard error of the
    mean; the band of the $l_\phi$-averaged curve (dashed) is the
    standard deviation over $l_\phi$, and the dotted line its asymptotic
    value. At early times, before the walls form, $v_{\rm AVFE}$ exceeds
    unity and lies outside the plotted range.}
    \label{Vlp}
\end{figure}

A similar behavior is observed for the RMS velocity, measured with the
AVFE, Eq.~\eqref{AVFE}, in Fig.~\ref{Vlp}. Before $\tau\approx35$
($\tau\approx50$ for $l_\phi=40$) the field has not yet organized into
walls and $v_{\rm AVFE}$ exceeds unity, outside the plotted range (see
Sec.~\ref{II.B.2}). Once the walls have formed, the velocity remains high,
$v\approx0.8$, during the core growth stage, and it decreases after its
end, $\tau_{\rm cg}=122$. All curves then relax towards a common value for
$\tau>400$. A small residual dependence on $l_\phi$ remains, with $v$ ranging from $0.47$ for $l_\phi=5$ to $0.44$ for $l_\phi=40$.

The RMS velocity therefore also approaches a constant value,
\begin{equation}\label{V_fis}
    v = 0.46 \pm 0.01,
\end{equation}
where, as for $\mathcal{A}$, the central value is the time average of the
$l_\phi$-averaged curve over $400<\tau\le500$ and the uncertainty is the
standard deviation of the six single-$l_\phi$ time averages. This
confirms that the network reaches a scaling regime in which both $\mathcal{A}$ and $v$ remain approximately constant. 

The RMS velocity shown in Fig.~\ref{Vlp} has been measured with the AVFE, Eq.~\eqref{AVFE}. In this section we compare it with the estimator commonly used in the literature, $v_{\rm V}$, Eq.~\eqref{v}, and use the energy distribution of the walls to measure the ratio $\delta$, Eq.~\eqref{eq:delta}, which relates the two estimators through Eq.~\eqref{eq:vV_vAVFE}.

\begin{figure}[t]
\centering
\includegraphics[width=\columnwidth]{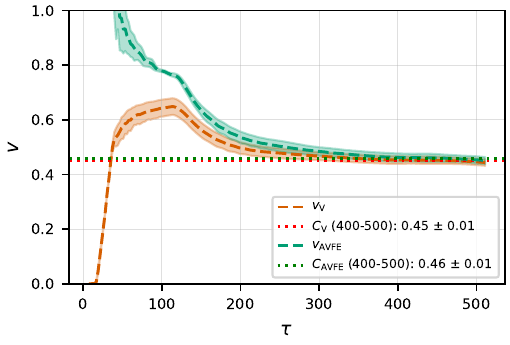}
\caption{RMS velocity of the physical simulations averaged over
$l_\phi$, measured with the AVFE, Eq.~\eqref{AVFE}, and with
$v_{\rm V}$, Eq.~\eqref{v}. The bands show the standard deviation over
$l_\phi$, and the dotted lines the time averages over
$400<\tau\le500$. Before the walls form, $v_{\rm AVFE}$ exceeds unity
and lies outside the plotted range.}
\label{V_konpa}
\end{figure}

Figure~\ref{V_konpa} shows both estimators for the physical simulations,
averaged over $l_\phi$. In the scaling regime they agree closely: over
$400<\tau\le500$ we obtain $v_{\rm AVFE}=0.46\pm0.01$ and
$v_{\rm V}=0.45\pm0.01$, where, as for Eqs.~\eqref{A_fis}
and~\eqref{V_fis}, the central values are time averages of the
$l_\phi$-averaged curves and the uncertainties are the standard
deviations of the single-$l_\phi$ time averages. For each $l_\phi$
separately, the ratio $v_{\rm V}/v_{\rm AVFE}$ lies between $0.980$ and
$0.984$, so the difference between the two estimators is systematic and
much smaller than the dependence on $l_\phi$.

At early times the two estimators differ substantially. Before
$\tau\approx35$ the field is not yet organized into walls: $v_{\rm V}$
stays below unity by construction, while $v_{\rm AVFE}$ is larger than
one, which shows that $E_\pi^w/E_\nabla^w$ cannot be interpreted as a
wall velocity at this stage. Once the walls have formed,
$v_{\rm AVFE}\approx0.8$ during the core growth stage, while $v_{\rm V}$
reaches a maximum of about $0.65$ at $\tau\approx110$. After the end of
core growth both estimators decrease, and they converge for
$\tau\gtrsim300$.

\begin{figure*}[t]
\centering
\includegraphics[width=0.49\textwidth]{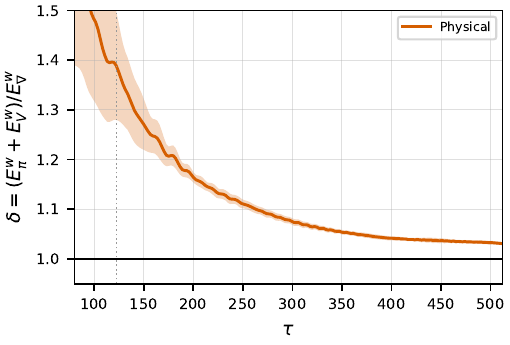}\hfill
\includegraphics[width=0.49\textwidth]{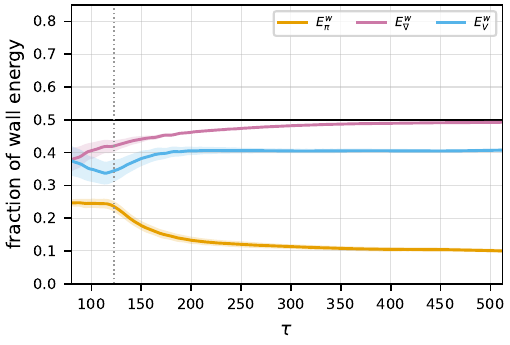}
\caption{Energy distribution of the walls in the physical simulations,
averaged over $l_\phi$. Left: ratio
$\delta=(E_\pi^w+E_V^w)/E_\nabla^w$, Eq.~\eqref{eq:delta}; the
horizontal line marks the value $\delta=1$ of boosted static walls.
Right: kinetic, gradient and potential fractions of the wall energy; the
horizontal line marks the value $1/2$ expected for the gradient fraction
of boosted static walls. The bands show the standard deviation over
$l_\phi$, and the dotted vertical line marks the end of the core growth
stage, $\tau_{\rm cg}$.}
\label{fig:energy}
\end{figure*}

To understand this behavior, we show in Fig.~\ref{fig:energy} the wall
energies $E_i^w$, computed as potential-weighted sums over the lattice,
which restrict them to the walls. For walls in the scaling regime, $E_\nabla^w=E_\pi^w+E_V^w$, so that $\delta=1$, and the
kinetic, gradient and potential fractions of the wall energy are
$v^2/2$, $1/2$ and $(1-v^2)/2$, respectively.

During the core growth stage the walls are far from this configuration:
$\delta\approx1.4$, the kinetic energy accounts for about $25\%$ of the
wall energy, and the gradient fraction, about $0.42$, is well below
$1/2$. This excess of kinetic energy is responsible both for the large
values of $v_{\rm AVFE}$ and for the difference between the two
estimators at early times, since Eq.~\eqref{eq:vV_vAVFE} gives
$v_{\rm V}/v_{\rm AVFE}=\delta^{-1/2}\approx0.85$, as observed in
Fig.~\ref{V_konpa}. It is also at the origin of the velocity overshoot
of the physical simulations with respect to PRS discussed in
Sec.~\ref{VI.B}. After the end of core growth, $\delta$ decreases
steadily, the kinetic fraction drops to about $0.13$ by $\tau\approx200$,
and the gradient fraction approaches $1/2$.

At late times $\delta$ remains slightly above unity. Averaging over
$400<\tau\le500$ we find
\begin{equation}
    \delta=1.037\pm0.003,
\end{equation}
with the central value and the uncertainty computed as for
$\mathcal{A}$. The kinetic and potential energy therefore exceed the
gradient energy by about $4\%$, which we attribute to field oscillations such as scalar radiation and excitations of the wall profile. By
Eq.~\eqref{eq:vV_vAVFE} this gives $v_{\rm V}/v_{\rm AVFE}=0.982$. The late-time energy
fractions are $0.10$ (kinetic), $0.49$ (gradient) and $0.41$
(potential), compared with $v^2/2=0.11$, $1/2$ and $(1-v^2)/2=0.39$ for
boosted static walls with $v=0.46$. The walls therefore behave as
boosted static profiles to within a few percent in the scaling regime.

Both estimators thus give a consistent measurement of the scaling
velocity, and their $2\%$ difference provides an estimate of the
systematic uncertainty associated with the choice of estimator, which is
smaller than the uncertainty due to the residual dependence on
$l_\phi$. We use the AVFE throughout the paper, since it relies on fewer
assumptions: it only requires the walls to move as rigid profiles, and
not that this profile is the static solution, which $\delta\neq1$ shows
is not exactly satisfied.

\subsection{Diffusion}
\label{IV.C}

\begin{figure*}[t]
\centering
\includegraphics[width=0.4\textwidth]{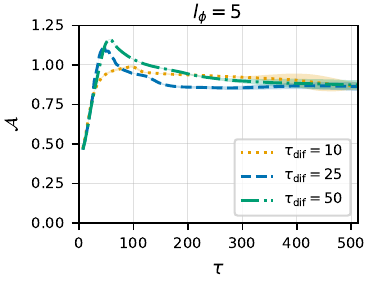}\hspace{0.04\textwidth}%
\includegraphics[width=0.4\textwidth]{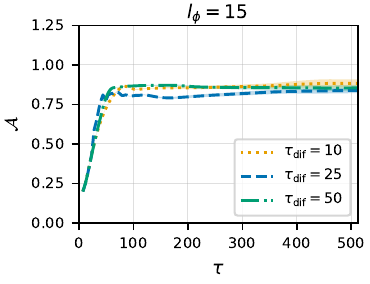}\\[4pt]
\includegraphics[width=0.4\textwidth]{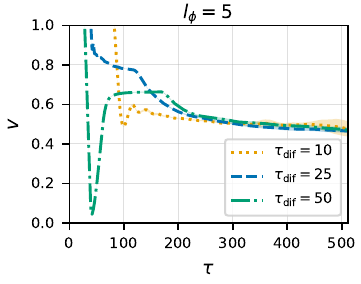}\hspace{0.04\textwidth}%
\includegraphics[width=0.4\textwidth]{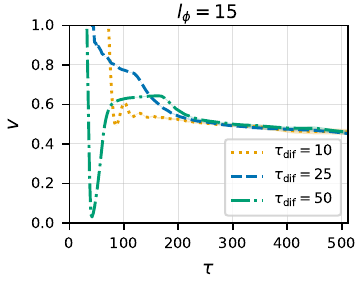}
\caption{Area parameter (top) and RMS velocity, measured with the AVFE
(bottom), for diffusion times $\tau_{\rm dif}=10$ (dotted), $25$
(dashed) and $50$ (dash-dotted), for $l_\phi=5$ (left) and $15$
(right). Shaded regions show the standard error of the mean over
realizations. Before the walls form, $v_{\rm AVFE}$ exceeds unity and
lies outside the plotted range.}
\label{fig:dif}
\end{figure*}

To assess the dependence of the network evolution on the diffusion
time, we compare simulations with $\tau_{\rm dif}=10$, $25$ and $50$
for two initial correlation lengths, $l_\phi=5$ and $15$. The core-growth
time is computed for each case, giving $\tau_{\rm cg}=77.46$, $122.47$
and $173.21$, respectively. Each case is averaged over independent realizations, and the shaded bands show the standard
error of the mean. The results for the area parameter and the RMS
velocity are shown in Fig.~\ref{fig:dif}, with one panel per value of
$l_\phi$.

The role of the diffusion stage is to remove the energy introduced
artificially by the random initial conditions, which do not correspond
to a physical field configuration. The diffusion time should therefore
be long enough to dissipate this spurious energy, but not so long that
it also removes the energy that drives the subsequent evolution of the
network.

At late times, $\tau\gtrsim300$, the area parameter is independent of
the diffusion time within the statistical uncertainties for the
correlation lengths (top row of Fig.~\ref{fig:dif}). The diffusion
time affects the transient instead. For $\tau_{\rm dif}=50$ the
diffusion removes more energy than was introduced by the initial
conditions, and it effectively freezes the network. The walls then
annihilate less efficiently once the dynamical evolution begins,
which produces a larger overshoot of $\mathcal{A}$, most visibly for
$l_\phi=5$, and a longer relaxation towards the scaling value.

The RMS velocity (bottom row) shows a clearer dependence on
$\tau_{\rm dif}$. For $\tau_{\rm dif}=10$, $v_{\rm AVFE}$ remains above
unity until $\tau\approx75$, close to the end of the core growth stage,
indicating that the field has not yet organized into walls
(Sec.~\ref{II.B.2}). It then oscillates strongly, between $v\approx0.4$ and
$0.75$, before settling at $v\approx0.5$--$0.55$ by $\tau\approx150$. For
$\tau_{\rm dif}=25$ the walls form by $\tau\approx35$, and the velocity
stays at $v\approx0.8$ until the end of core growth, after which it
decreases and settles after $\tau\approx250$. For $\tau_{\rm dif}=50$ it
grows to $v\approx0.6$--$0.65$ and remains there until the end of core
growth, $\tau_{\rm cg}\approx173$, before decreasing. All cases converge
to the same asymptotic value by $\tau\approx300$. However, for
$\tau_{\rm dif}=10$ the diffusion is too short to remove the noise
introduced by the initial conditions. The early evolution then still
carries this artificial energy, and the results depend on the
particular initial realization.

There is therefore a trade-off in the choice of the diffusion time.
Too short a diffusion stage leaves the system attached to its
artificial initial conditions, while a too long one removes more
energy than necessary and delays the approach to scaling. We adopt
$\tau_{\rm dif}=25$ as a compromise: it removes the spurious initial
energy, and both observables reach their asymptotic values within a
time short enough to leave a clear scaling regime.

\section{PHASE SPACE ANALYSIS WITH THE VOS MODEL}
\label{V}

In Sec.~\ref{IV} we have shown that the network reaches a scaling regime, in which both the area parameter and the RMS velocity approach constant values. In this section we interpret this result within the velocity-dependent one-scale (VOS) model~\cite{martins1996evolution,Martins:2000cs,Avelino:2005kn}, which describes the evolution of the network in terms of its characteristic length and its RMS velocity. In this description, scaling corresponds to a fixed point of the evolution in the phase space of these two variables. This provides an additional test that our simulations reach scaling, since the measured trajectories must approach the fixed point as an attractor, and it allows us to characterize the scaling solution through the two phenomenological parameters of the model, which we calibrate from the measured scaling values.

\subsection{VOS model for domain wall networks}
\label{V.A}

The VOS model describes the network by a single length scale $L$, the typical separation between walls, together with the RMS velocity $v$. In field-theory simulations, $L$ is identified with the ratio between the physical volume and the physical wall area~\cite{Leite_2011,Leite:2012vn,Martins:2016ois},
\begin{equation}\label{length1}
L=\frac{V_{\rm ph}}{A_{\rm ph}},
\end{equation}
where $A_{\rm ph}=a^2A$ and $V_{\rm ph}=a^3V$. This is the length scale that enters the area parameter: using $t=a\tau/2$ in the radiation era, Eq.~\eqref{A2} can be written as $\mathcal{A}=A_{\rm ph}\,t/V_{\rm ph}=t/L$.

The VOS equations for domain walls are obtained by averaging the equations of motion of thin walls over the network, which gives the evolution of the wall energy density and of the RMS velocity, and by adding phenomenological terms that account for the processes that the averaging cannot describe~\cite{Avelino:2005kn}. In terms of $L$ and $v$, they read
\begin{align}\label{dLdv}
\frac{dL}{dt} &= (1 + 3v^2)HL + c v, \\
\frac{dv}{dt} &= (1 - v^2)\left(\frac{k}{L} - 3Hv\right),
\end{align}
where $H$ is the Hubble rate. Note that the VOS equations are written in physical time. The first equation follows from the evolution of the energy density $\rho=\sigma/L$. The term $HL$ describes the dilution of walls at rest, whose energy density decreases as $a^{-1}$, so that $L$ grows with the scale factor; the term $3v^2HL$ accounts for the additional loss of the kinetic energy of moving walls due to the expansion; and the term $cv$ describes the energy lost through the interactions of the walls, such as the collapse of closed walls and the emission of scalar radiation, which occur at a rate proportional to the frequency $v/L$ with which walls encounter each other. Its efficiency is set by the energy-loss parameter $c$. The second equation is the averaged momentum equation of the walls. The term $k/L$ describes the acceleration of the walls produced by their curvature, whose typical radius is of order $L$, with an efficiency given by the momentum parameter $k$; the term $-3Hv$ describes the damping of the wall momentum by the expansion; and the factor $1-v^2$ ensures that $v<1$. In this work we use the simplest formulation of the model, with constant $k$ and $c$~\cite{Avelino:2005kn}.

\subsection{Scaling solutions}
\label{V.B}

For a power-law expansion, $a\propto t^p$, the VOS equations admit scaling solutions in which the network evolves self-similarly, with the characteristic length proportional to cosmic time and a constant velocity~\cite{Avelino:2005kn},
\begin{equation}\label{length2}
L = x_*\, t, \qquad v=v_*,
\end{equation}
with
\begin{equation}\label{epsilon}
x_*^2 = \frac{k (k + c)}{3p(1 - p)},
\end{equation}
\begin{equation}\label{v^2}
v_*^2 = \frac{1 - p}{3p}\,\frac{k}{k + c}.
\end{equation}
These expressions show that a linear scaling solution with $v_*<1$ exists for any $c\ge0$ provided that $p > 1/4$. This is the regime that we aim to reach and characterize in our simulations, which corresponds to constant values of both $\mathcal{A}$ and $v$.

\subsection{Fixed point and phase space structure}
\label{V.C}

Since our numerical simulations are performed in a radiation-dominated Universe, we set $p = 1/2$, so that $H = 1/(2t)$. In terms of the variables $(x, v)$, the VOS equations become~\cite{Avelino:2005kn}
\begin{align}\label{rxtv}
t\dot{x} &= \frac{1 + 3v^2}{2}x + c v - x \,, \\
t\dot{v} &= (1 - v^2)\left(\frac{k}{x} - \frac{3v}{2}\right) \,,
\end{align}
where here dots denote derivatives with respect to cosmic time. The scaling solution is the fixed point of this system, $\dot{x} = \dot{v} = 0$, which gives
\begin{equation}\label{xstar}
x_* = \sqrt{\frac{4k(k + c)}{3}},
\end{equation}
\begin{equation}\label{vstar}
v_* = \sqrt{\frac{k}{3(k + c)}}.
\end{equation}
For positive $k$ and $c$ this fixed point is an attractor, so that networks starting from different initial conditions converge towards it. These expressions can be inverted to write the phenomenological parameters directly in terms of the fixed-point values~\cite{Avelino:2005kn},
\begin{equation}\label{fixed-point}
k = \frac{3}{2}\,x_* v_*, \qquad
c = \frac{x_*}{2v_*}\left(1 - 3v_*^2\right).
\end{equation}
Once the network has reached scaling, its measured values of $x=1/\mathcal{A}$ and $v$ therefore determine $k$ and $c$, and the VOS model can then be used to compare the full trajectories of the simulations in the $(x,v)$ plane with the predicted flow towards the fixed point.

\subsection{VOS calibration}
\label{V.D}

We now calibrate the VOS model using the scaling values of Eqs.~\eqref{A_fis} and~\eqref{V_fis}, with $x_*=1/\mathcal{A}$, and $v_*=v$, and obtain $k$ and $c$ from Eq.~\eqref{fixed-point}. To estimate their uncertainties, we compute $k$ and $c$ separately for each $l_\phi$ from the late-time ($400<\tau\le500$) values of $x$ and $v$, and take the standard deviation across $l_\phi$, as for $\mathcal{A}$ and $v$ in Sec.~\ref{IV}. The values for each $l_\phi$ are given in Table~\ref{tab:vos_fis}.

\begin{table}[t]
  \centering
  \caption{Late-time ($400<\tau\le500$) fixed-point values $(x_*,v_*)$ of the physical simulations and VOS parameters $(k,c)$ obtained from Eq.~\eqref{fixed-point}, for each initial correlation length $l_\phi$, with $v_*$ measured with the AVFE. The last two rows give the mean over $l_\phi$ and the standard deviation across $l_\phi$, which we quote as the global values and their uncertainties.}
  \label{tab:vos_fis}
  \renewcommand{\arraystretch}{1.15}
  \begin{tabular*}{\linewidth}{@{\extracolsep{\fill}}ccccc}
    \hline
    $l_\phi$ & $x_*$ & $v_*$ & $k$ & $c$ \\
    \hline
    5 & 1.154 & 0.473 & 0.818 & 0.402 \\
    10 & 1.173 & 0.473 & 0.832 & 0.408 \\
    15 & 1.199 & 0.467 & 0.839 & 0.444 \\
    20 & 1.195 & 0.457 & 0.819 & 0.490 \\
    30 & 1.246 & 0.447 & 0.836 & 0.557 \\
    40 & 1.273 & 0.441 & 0.841 & 0.604 \\
    \hline
    Mean & 1.207 & 0.460 & 0.831 & 0.484 \\
    SD   & 0.045 & 0.014 & 0.010 & 0.082 \\
    \hline
  \end{tabular*}
\end{table}

The fixed point of the physical simulations is
\begin{equation}\label{fp_fis}
    x_* = 1.21 \pm 0.04, \qquad v_* = 0.46 \pm 0.01,
\end{equation}
and the corresponding VOS parameters are
\begin{equation}\label{k_fis}
    k = 0.83 \pm 0.01 \,,
\end{equation}
and
\begin{equation}\label{c_fis}
    c = 0.48 \pm 0.08 \,.
\end{equation}
The momentum parameter is determined much more precisely than the energy-loss parameter, because it is almost independent of the initial correlation length, while $c$ absorbs the residual dependence on $l_\phi$ discussed in Sec.~\ref{IV}. As shown in Table~\ref{tab:vos_fis}, the spread of $k$ across $l_\phi$ is about $1\%$, whereas $c$ grows steadily with $l_\phi$, by about $50\%$ between $l_\phi=5$ and $40$. The memory of the initial correlation length that remains at $\tau\sim500$ is therefore carried almost entirely by the energy-loss term, and in the $(x,v)$ plane it appears as a displacement of the fixed point towards larger $x_*$ and smaller $v_*$, the same trend seen in Figs.~\ref{Alp} and~\ref{Vlp}.

Previous calibrations of the VOS model for domain walls with constant $k$ and $c$~\cite{Leite_2011,Leite:2012vn,Martins:2016ois} were all obtained from PRS simulations, with a different PRS prescription and simulation setup. To our knowledge, no previous calibration is based on simulations that evolve the physical equations of motion, so the values above cannot be compared directly with earlier work. We comment on those calibrations in Sec.~\ref{VI.A}, in the context of our PRS results.

\begin{figure}[t]
    \centering
    \includegraphics[width=\columnwidth]{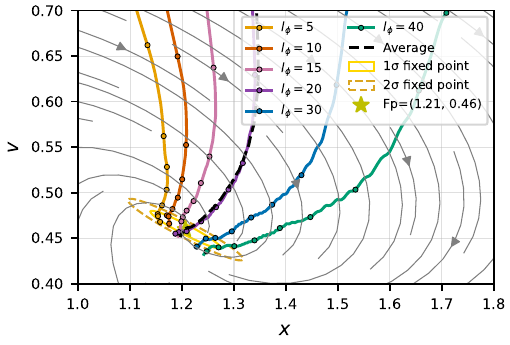}
    \caption{Phase-space diagram of the network evolution in terms of the dimensionless variables $(x, v)$. The solid lines correspond to the VOS model predictions using the calibrated parameters, while the star denotes the fixed point. Solid points indicate the time evolution at intervals of \(\Delta\tau=50\), from \(\tau=150\) to \(\tau=500\). The ellipses show the $68\%$ and $95\%$ regions of the fixed point, computed from the sample covariance of the fixed points of the individual initial correlation lengths (Table~\ref{tab:vos_fis}), which includes their strong anticorrelation, with correlation coefficient $-0.96$.}
    \label{FElp}
\end{figure}

In Fig.~\ref{FElp} we show the evolution of the network in the $(x, v)$ plane, together with the trajectories predicted by the VOS model using the calibrated parameters. The simulations converge towards the fixed point, approaching the scaling solution as an attractor in phase space, and their trajectories follow the predicted flow qualitatively.

The convergence of all simulations towards the fixed point confirms, from the point of view of the VOS model, that the network reaches the scaling solution. With only two phenomenological parameters, the model captures the attractor nature of this solution and the main features of the approach to it, although it does not reproduce all the details of the evolution. It therefore provides a useful effective framework to characterize the scaling regime of domain wall networks and to extrapolate it beyond the dynamical range accessible to simulations.

\section{PRS RESULTS}
\label{VI}

The physical simulations of Sec.~\ref{IV} reach the scaling regime, but the core growth stage needed to keep the walls resolved delays the start of the physical evolution until $\tau_{\rm cg}=122$, which reduces the time that the network can spend in scaling. In this section we use PRS simulations, which keep the comoving wall thickness constant and require no core growth stage (Sec.~\ref{III.C}), to follow the scaling regime over a longer time interval. We follow the same structure as in Secs.~\ref{IV} and~\ref{V}: we first characterize the scaling solution obtained with PRS and calibrate the VOS model with it (Sec.~\ref{VI.A}), then validate the PRS prescription by comparing it with the physical simulations (Sec.~\ref{VI.B}), and finally test whether scaling is also reached from different initial conditions (Sec.~\ref{VI.C}).

\subsection{Scaling characterization with PRS}
\label{VI.A}

We perform PRS simulations for the same six values of the initial correlation length $l_\phi$ considered in Sec.~\ref{IV}, with $n_r=6-9$ independent realizations for each value, and compute ensemble averages. Since the full equations of motion start at $\tau_{\rm dif}=25$, the convergence towards scaling can be followed over a longer time interval than in the physical case.

\begin{figure}[t]
    \centering
    \includegraphics[width=\columnwidth]{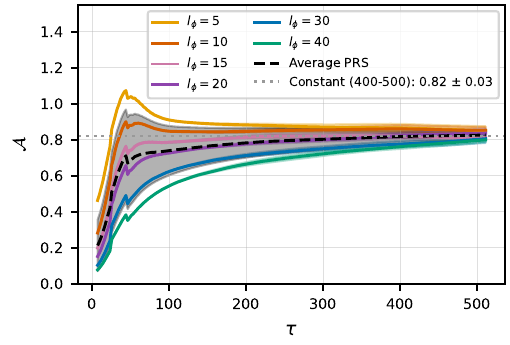}
    \caption{Area parameter $\mathcal{A}$ in PRS simulations for different initial correlation lengths $l_\phi$. Shaded regions show the standard error of the mean. The dashed line is the average over $l_\phi$, with its band given by the standard deviation over $l_\phi$, and the dotted line its asymptotic value.}
    \label{Aprsfis}
\end{figure}

The evolution of the area parameter is shown in Fig.~\ref{Aprsfis}. As in the physical simulations, the initial density of domain walls strongly depends on $l_\phi$, with smaller correlation lengths leading to higher initial values of $\mathcal{A}$ and larger correlation lengths starting from lower values. Despite these differences, all simulations approach a common scaling value. As in the physical case, a residual dependence on $l_\phi$ of a few percent remains at late times, with $\mathcal{A}$ decreasing from $0.86$ for $l_\phi=5$ to $0.78$ for $l_\phi=40$, and we include it in the uncertainty. We obtain
\begin{equation}
    \mathcal{A} = 0.82 \pm 0.03\,,
\end{equation}
with the central value and uncertainty computed as in Sec.~\ref{IV} (time
average of the $l_\phi$-averaged curve over $400<\tau\le500$, and standard
deviation of the single-$l_\phi$ time averages), in agreement with the
physical value, $\mathcal{A}=0.83\pm0.03$.

\begin{figure}[t]
    \centering
    \includegraphics[width=\columnwidth]{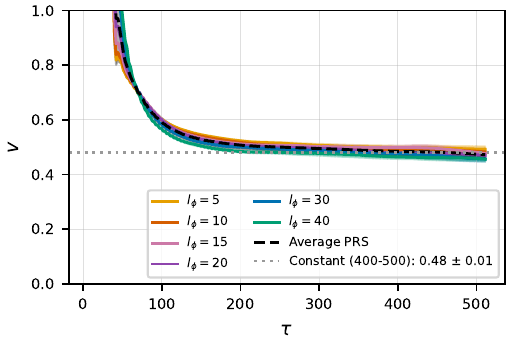}
    \caption{RMS velocity $v$, measured with the AVFE, in PRS simulations for different $l_\phi$. Shaded regions show the standard error of the mean; the band of the $l_\phi$-averaged curve (dashed) is the standard deviation over $l_\phi$. Before the walls form, $v_{\rm AVFE}$ exceeds unity and lies outside the plotted range.}
    \label{Vprsfis}
\end{figure}

The RMS velocity, shown in Fig.~\ref{Vprsfis}, behaves in the same way. While small differences are present at early times, all simulations converge towards a common constant value at late times,
\begin{equation}
    v = 0.48 \pm 0.01,
\end{equation}
obtained in the same way, and compatible with the physical value, $v=0.46\pm0.01$. Both observables therefore become constant, and the PRS simulations reach the scaling regime. As in the physical case, the memory of the initial correlation length is strongly suppressed at late times, although a residual effect of a few percent remains within the accessible dynamical range.

\begin{figure}[t]
    \centering
    \includegraphics[width=\columnwidth]{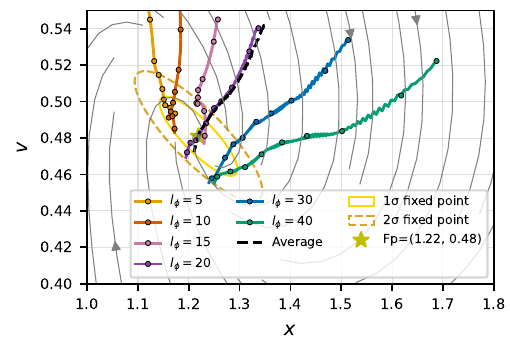}
    \caption{Phase-space diagram of the PRS network evolution in terms of the dimensionless variables $(x, v)$. The solid lines correspond to the VOS model predictions using the calibrated parameters, while the star denotes the fixed point. The ellipses show the $68\%$ and $95\%$ regions of the fixed point, computed as in Fig.~\ref{FElp} from the values of Table~\ref{tab:vos_prs}, with correlation coefficient $-0.84$.}
    \label{FEprsfis}
\end{figure}

Following the procedure of Sec.~\ref{V.D}, the fixed point of the PRS simulations is
\begin{equation}
    x_* = 1.22 \pm 0.05, \qquad v_* = 0.48 \pm 0.01,
\end{equation}
and the corresponding VOS parameters are
\begin{equation}\label{k_PRS}
    k = 0.88 \pm 0.02 \,,
\end{equation}
and
\begin{equation}\label{c_PRS}
    c = 0.39 \pm 0.08 \,,
\end{equation}
with the same procedure for the uncertainties (mean and standard deviation over $l_\phi$ of the single-$l_\phi$ values, given in Table~\ref{tab:vos_prs}). As in the physical case, $k$ is nearly independent of $l_\phi$, with a spread of about $2\%$, while $c$ grows by about $60\%$ between $l_\phi=5$ and $40$.

\begin{table}[t]
  \centering
  \caption{Same as Table~\ref{tab:vos_fis}, for the PRS simulations.}
  \label{tab:vos_prs}
  \renewcommand{\arraystretch}{1.15}
  \begin{tabular*}{\linewidth}{@{\extracolsep{\fill}}ccccc}
    \hline
    $l_\phi$ & $x_*$ & $v_*$ & $k$ & $c$ \\
    \hline
    5 & 1.163 & 0.496 & 0.865 & 0.307 \\
    10 & 1.167 & 0.491 & 0.859 & 0.331 \\
    15 & 1.228 & 0.493 & 0.909 & 0.336 \\
    20 & 1.204 & 0.477 & 0.860 & 0.403 \\
    30 & 1.270 & 0.468 & 0.891 & 0.465 \\
    40 & 1.283 & 0.462 & 0.888 & 0.501 \\
    \hline
    Mean & 1.219 & 0.481 & 0.879 & 0.391 \\
    SD   & 0.051 & 0.014 & 0.020 & 0.079 \\
    \hline
  \end{tabular*}
\end{table}
 The fixed-point separation $x_*$ agrees with the physical one. The momentum parameter is slightly larger than the physical value, $k=0.83\pm0.01$, reflecting the slightly higher central value of the PRS velocity, while the energy-loss parameter is compatible with the physical value within its uncertainty. In Fig.~\ref{FEprsfis} we show the evolution of the PRS simulations in phase space. All simulations approach the fixed point as an attractor, confirming that they reach scaling, although their trajectories follow the VOS predictions less closely than in the physical case, since the PRS evolution is an approximation to the physical one.

Previous calibrations of the VOS model for domain walls with constant $k$ and $c$ are also based on PRS simulations. Those simulations use the original PRS prescription, with $\alpha=3$ and $\beta=0$ in Eq.~\eqref{eom_prs_original}, a different wall thickness and different initial conditions, so the comparison can only be indicative. Restricting it to the radiation era, Ref.~\cite{Leite_2011} obtained $k=0.8\pm0.1$ and $c=0.7\pm0.3$, in agreement with our values. Other calibrations combine several expansion rates~\cite{Leite_2011,Leite:2012vn} and are therefore not directly comparable with a radiation-era calibration. Ref.~\cite{Martins:2016ois} concludes that a single pair of constant parameters cannot describe all expansion rates, and extends the model with a velocity-dependent momentum parameter and an additional energy-loss term, calibrated jointly over many expansion rates; its preferred description is therefore different from the constant-parameter model used here. The constant parameters it quotes for the radiation era alone, $k=0.66\pm0.04$ and $c=0.81\pm0.04$, follow from the same fixed-point relations, Eq.~\eqref{fixed-point}, and their difference from ours mainly reflects the lower velocities of those simulations, shown below. At the level of the observables, the radiation-era scaling values $L/t\simeq1.14$--$1.28$ reported in Refs.~\cite{Leite_2011,Leite:2012vn,Martins:2016ois} agree with our $x_*=1.22\pm0.05$, whereas their velocities are lower. Those works quote $\gamma v\simeq0.42$--$0.48$, which corresponds to $v\simeq0.39$--$0.43$, lower than our PRS value, $v=0.48\pm0.01$. A possible origin of the lower velocities is the larger damping coefficient $\alpha=3$ used in those works.

\subsection{PRS validation}
\label{VI.B}

\begin{figure}[t]
    \centering
    \includegraphics[width=\columnwidth]{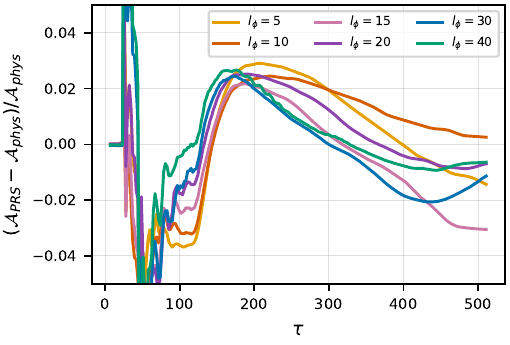}
    \caption{Relative difference in the area parameter between PRS and
    physical simulations,
    $(\mathcal{A}_{\rm PRS}-\mathcal{A}_{\rm phys})/\mathcal{A}_{\rm phys}$,
    for different initial correlation lengths $l_\phi$.}
    \label{Aerlatibo}
\end{figure}

\begin{figure}[t]
    \centering
    \includegraphics[width=\columnwidth]{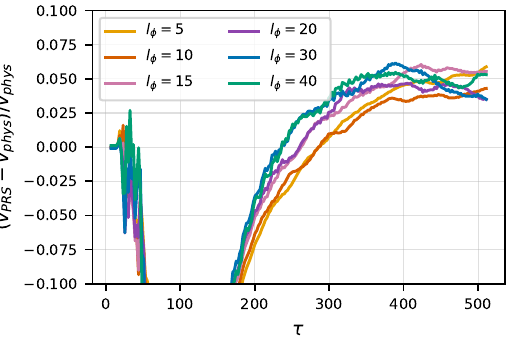}
    \caption{Relative difference in the RMS velocity between PRS and
    physical simulations, $(v_{\rm PRS}-v_{\rm phys})/v_{\rm phys}$, with
    both velocities measured with the AVFE, for different initial
    correlation lengths $l_\phi$.}
    \label{Verlatibo}
\end{figure}

We now assess the validity of the PRS approximation by comparing its results with the physical simulations of Sec.~\ref{IV}, which have the same initial correlation lengths and initial conditions. We first quantify the differences between the two approaches through the relative differences
$(\mathcal{A}_{\rm PRS}-\mathcal{A}_{\rm phys})/\mathcal{A}_{\rm phys}$
and $(v_{\rm PRS}-v_{\rm phys})/v_{\rm phys}$, shown in
Figs.~\ref{Aerlatibo} and~\ref{Verlatibo}.

The area parameter shows good agreement between the two approaches.
At late times the relative differences remain below $3\%$, and they
are consistent with zero within the statistical uncertainties. PRS
therefore reproduces the scaling value of this observable.

The differences in the RMS velocity are larger during the early
evolution, where they reach several tens of percent: the physical simulations
keep a high velocity, $v\approx0.8$, during the core growth stage, which
is absent in PRS (see Sec.~\ref{IV.B}). After $\tau\approx250$ the two velocities are
comparable, and at the end of the simulations they agree within their
uncertainties.

\begin{figure*}[t]
\centering
\includegraphics[width=0.32\textwidth]{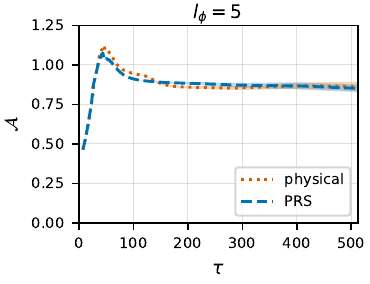}\hfill
\includegraphics[width=0.32\textwidth]{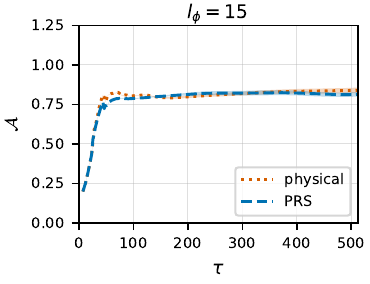}\hfill
\includegraphics[width=0.32\textwidth]{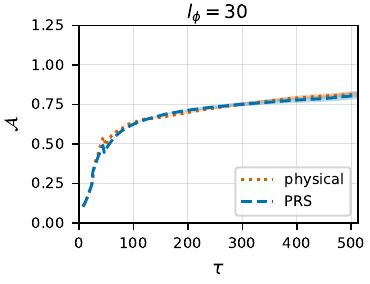}\\[2pt]
\includegraphics[width=0.32\textwidth]{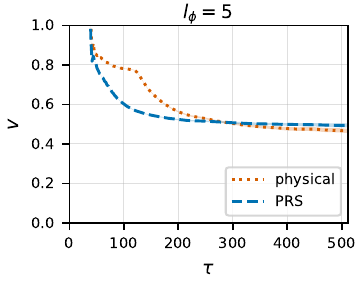}\hfill
\includegraphics[width=0.32\textwidth]{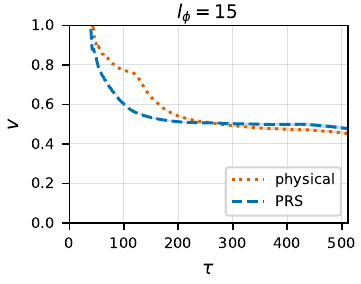}\hfill
\includegraphics[width=0.32\textwidth]{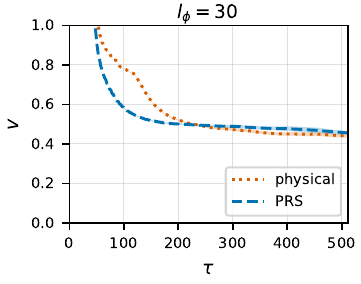}
\caption{Area parameter (top) and RMS velocity (bottom) in physical
(dotted) and PRS (dashed) simulations. From left to right,
$l_\phi=5$, $15$ and $30$. Shaded regions show the standard error of
the mean over realizations.}
\label{fig:prs}
\end{figure*}

To compare the time evolution directly, Fig.~\ref{fig:prs} shows both
approaches for three representative initial correlation lengths,
$l_\phi=5$, $15$ and $30$.

The area parameter (top row) evolves almost identically in both
approaches, and the curves overlap within their uncertainties from
$\tau\approx150$ onwards. The RMS velocity (bottom row) differs mainly
in the transient. The physical simulations remain at $v\approx0.8$
until the end of core growth, $\tau_{\rm cg}=122$, and only then
decrease, whereas the PRS velocity relaxes directly towards its
asymptotic value. Taking for each
run the time average over $400<\tau\le500$, with the time-averaged
standard error of the mean as its uncertainty, the differences amount to
$1.4$--$2.3$ times the combined statistical uncertainty, and the scaling
values obtained in Secs.~\ref{IV} and~\ref{VI.A}, $v=0.46\pm0.01$ and
$v=0.48\pm0.01$, are compatible.

The main practical advantage of the PRS prescription is that the full equations of motion start at $\tau_{\rm dif}=25$, instead of at the end of core growth, $\tau_{\rm cg}=122$. To quantify how much of this advantage translates into an earlier onset of scaling, we consider the simulations with $l_\phi=15$ and $20$, whose evolution lies closest to the $l_\phi$-averaged scaling values (Sec.~\ref{IV.A}), and determine the time after which both $\mathcal{A}$ and $v$ remain within $5\%$ of their late-time values ($400<\tau\le500$) until $\tau=512$. Its uncertainty is estimated by bootstrap resampling of the independent realizations. For $l_\phi=15$ this happens at $\tau=315\pm59$ in the physical simulations and at $\tau=182\pm47$ in the PRS ones, so that the PRS network enters scaling $133\pm76$ units of conformal time earlier. For $l_\phi=20$ the onset times, $\tau=318\pm30$ and $297\pm54$, are compatible within their uncertainties. In this case the area parameter is still growing slowly at late times in both prescriptions, by $2$--$3\%$ per $100$ units of conformal time, so that the onset of scaling is limited by the slow approach of the network rather than by the core growth stage. Combining both correlation lengths, the PRS simulations enter scaling $65\pm48$ units of conformal time earlier, in agreement with the $97$ units spent in core growth in the physical simulations.

Overall, these results show that the PRS approximation reproduces the
scaling values of the area parameter and of the RMS velocity within
their uncertainties, while allowing the network to reach scaling earlier and to remain in it for longer. This supports the use of PRS for systematic studies
of the scaling properties of domain wall networks. However, the
differences during the transient show that PRS should not be taken as
a faithful description of the full physical evolution of the network.

\subsection{Different initial conditions}
\label{VI.C}

Since scaling is an attractor, it should be reached independently of the initial conditions, provided that the dynamical range is large enough. To test this, we repeat the analysis
with an alternative choice of initial conditions employed in
the literature~\cite{Dankovsky:2024zvs}. This allows a direct
comparison with previous studies, and it tests whether a network that
starts far from the scaling solution reaches it within the available
dynamical range.

\begin{figure}[t]
    \centering
    \includegraphics[width=\columnwidth]{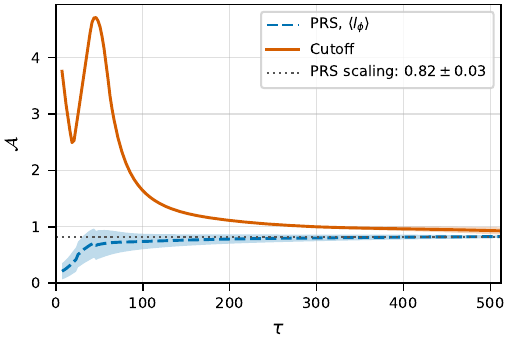}
    \caption{Area parameter for the cutoff initial conditions (solid)
    and for the PRS simulations of Sec.~\ref{VI.A} averaged over $l_\phi$
    (dashed). The dotted line marks the PRS scaling value. Shaded
    regions show the standard error of the mean for the cutoff runs and
    the standard deviation over $l_\phi$ for the PRS average.}
    \label{Avikman}
\end{figure}

\begin{figure}[t]
    \centering
    \includegraphics[width=\columnwidth]{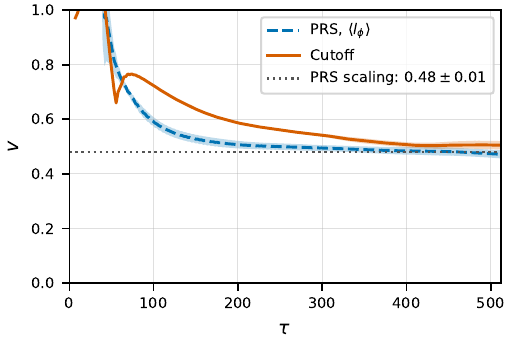}
    \caption{RMS velocity for the cutoff initial conditions (solid) and
    for the PRS simulations of Sec.~\ref{VI.A} averaged over $l_\phi$
    (dashed). The dotted line marks the PRS scaling value. Shaded
    regions show the standard error of the mean for the cutoff runs and
    the standard deviation over $l_\phi$ for the PRS average.}
    \label{Vvikman}
\end{figure}

We consider vacuum initial conditions with a sharp infrared cutoff,
which removes all modes with $k<k_{\rm cut}$:
\begin{equation}
\label{cutoff_ic}
P_\phi(k)=\frac{\Theta(k-k_{\rm cut})}{16\pi^3k},\qquad
P_\pi(k)=\frac{k\,\Theta(k-k_{\rm cut})}{16\pi^3},
\end{equation}
with $k_{\rm cut}=1$ in program units. No diffusion stage is applied: these initial conditions specify both the field and its conjugate momentum, and a diffusion stage would damp the momentum and modify the spectra of Eq.~\eqref{cutoff_ic}. The field therefore evolves directly from this configuration under the PRS equations of motion. We perform five
independent realizations. We compare their ensemble average with the
PRS results of Sec.~\ref{VI.A}, averaged over all initial correlation
lengths, in Figs.~\ref{Avikman} and~\ref{Vvikman}.

The cutoff initial conditions produce a network that is initially far
denser than the scaling one: the area parameter peaks at
$\mathcal{A}\approx4.7$ around $\tau\approx45$, more than five times the
scaling value (Fig.~\ref{Avikman}). The network then relaxes towards
scaling from above, but the relaxation is slow. At the end of the
simulation the area parameter is still decreasing, with
$\mathcal{A}=0.95\pm0.05$ over $400<\tau\le500$ (time average of the
ensemble mean, with the time-averaged standard error of the mean over
the five realizations as uncertainty), about $16\%$ above the
PRS value $\mathcal{A}=0.82\pm0.03$. For comparison, Ref.~\cite{Dankovsky:2026kjj} quotes $\mathcal{A}\simeq0.85$ for the vacuum initial conditions of Ref.~\cite{Dankovsky:2024zvs}, on which Eq.~\eqref{cutoff_ic} is based, and $\mathcal{A}\simeq1.2$ for initial spectra in which the infrared modes are smoothly suppressed. Our cutoff runs are still decreasing at the end of the simulation, so they are consistent with a slow relaxation towards the former value, but within our dynamical range they cannot discriminate between the two.

The RMS velocity (Fig.~\ref{Vvikman}) shows the same trend, but it
converges faster. After the walls form, the velocity reaches a local
maximum $v\approx0.77$ at $\tau\approx75$, decreases steadily, and
reaches $v=0.51\pm0.01$ at late times (computed as for $\mathcal{A}$),
compatible with the PRS value $v=0.48\pm0.01$.

These results highlight an important aspect of topological defects in general, and domain wall network evolution in particular. Although the scaling solution acts as an attractor, the
time needed to reach it depends sensitively on the initial
conditions, and configurations that start far from it may require a
larger dynamical range than is numerically accessible. Initial
conditions closer to the scaling solution, such as those of
Sec.~\ref{IV}, are therefore better suited to probing the asymptotic
regime within a finite simulation. Conversely, the apparent absence of
scaling in some simulations may reflect insufficient dynamical range
rather than a breakdown of the scaling hypothesis.

\section{DISCUSSION AND CONCLUSIONS}
\label{VII}

In this work, we have presented a detailed numerical study of the scaling evolution of domain wall networks in a radiation-dominated Universe, based on large-scale lattice simulations of a scalar field theory with a $\mathbb{Z}_2$ symmetry. The main goals of this study have been to characterize the scaling solution of domain wall networks, determine its corresponding fixed point in phase space, and establish a reliable numerical setup for studying the subsequent evolution of the network. In particular, reaching the scaling regime as early as possible is important for numerical studies of domain walls, since the available dynamical range is limited. A rapid approach to scaling therefore maximizes the range over which the scaling solution can be studied and provides a larger range of scales over which other effects in the evolution of the network can subsequently be investigated.

We have first focused on simulations using the physical equations of motion, $s=1$, which provide the main results of this work. For our reference configuration, with $\tau_{\rm dif}=25$, we have characterized the late-time scaling regime and found
\begin{equation}
\mathcal{A}=0.83\pm0.03,\qquad
v=0.46\pm0.01.
\end{equation}
The area parameter is consistent with most previous numerical studies, but lower than the recent value $\mathcal{A}\simeq1.2$ of Ref.~\cite{Dankovsky:2026kjj}, obtained with the same estimator. Our simulations resolve the final horizon with about three times more lattice spacings, so the difference does not stem from a lack of spatial resolution; it more likely reflects the different initial conditions, in line with the residual dependence on the initial correlation length that we observe. A residual dependence of a few percent nevertheless remains at the end of our simulations, with $\mathcal{A}$ decreasing as $l_\phi$ increases, and we include it in the quoted uncertainties.

The choice of the diffusion time was itself investigated as part of the
numerical analysis. The diffusion stage removes the energy introduced
artificially by the random initial conditions, so its duration must be
long enough to dissipate this spurious energy, but short enough not to
freeze the network. Comparing $\tau_{\rm dif}=10$, $25$ and $50$ for
two initial correlation lengths, we found that the late-time values of
both scaling observables are independent of $\tau_{\rm dif}$ within the
statistical uncertainties, and that the diffusion time only affects the
transient. Too short a diffusion stage leaves the system attached to its
artificial initial conditions. A too long one removes more energy than
necessary, which leads to a larger overshoot of the area parameter and
a longer transient in the RMS velocity, and delays the approach to
scaling. The intermediate
choice $\tau_{\rm dif}=25$ provides the best compromise, allowing both
observables to reach their scaling values fastest, and we adopted it for the simulations used to
characterize the scaling solution and determine the fixed point.

We have also compared two estimators of the RMS velocity. The estimator commonly used in the literature, $v_{\rm V}$, is the average velocity field estimator under the additional assumption that the walls are boosted static profiles, and the two are related exactly by the ratio $\delta=(E_\pi^w+E_V^w)/E_\nabla^w$. During core growth $\delta\approx1.4$ and the estimators differ by about $15\%$, but in the scaling regime $\delta=1.037\pm0.003$: the walls behave as boosted static profiles to within a few percent, and $v_{\rm V}$ lies $2\%$ below $v_{\rm AVFE}$. We use the AVFE, which relies on fewer assumptions, as our main estimator; its difference with $v_{\rm V}$ is smaller than the uncertainty due to the residual dependence on $l_\phi$.

The scaling observables were then used to calibrate the velocity-dependent one-scale (VOS) model. Identifying the VOS variable $x=L/t$ with $1/\mathcal{A}$, the fixed point of the physical simulations is
\begin{equation}
x_*=1.21\pm0.04,\qquad
v_*=0.46\pm0.01,
\end{equation}
and the corresponding VOS parameters are
\begin{equation}
k=0.83\pm0.01,\qquad
c=0.48\pm0.08.
\end{equation}
The resulting VOS trajectories reproduce qualitatively the evolution observed in the numerical simulations in the $(x,v)$ phase space and converge towards the measured fixed point. The momentum parameter is nearly independent of the initial correlation length, whereas the energy-loss parameter grows with $l_\phi$ and carries the residual memory of the initial conditions. To our knowledge, this is the first calibration of the VOS model for domain walls based on simulations that evolve the physical equations of motion; previous calibrations rely on PRS simulations with a different prescription, and we comment on them in the context of our PRS results. In this way, the VOS model provides an effective description of the large-scale evolution of the domain wall network and allows the numerical scaling solution to be characterized in terms of a well-defined fixed point.

Another important aspect of this analysis has been the assessment of the Press--Ryden--Spergel (PRS) approximation for domain wall networks. In the physical equations of motion, the physical wall thickness remains constant and consequently the comoving wall thickness decreases as the Universe expands, eventually leading to a loss of resolution. The PRS prescription instead modifies the field equations so that the comoving wall thickness remains constant, allowing the network to be evolved for a substantially larger dynamical range. By directly comparing PRS simulations with the physical simulations, we find that PRS reproduces the late-time scaling solution well. The scaling area parameter, $\mathcal{A}=0.82\pm0.03$, the RMS velocity, $v=0.48\pm0.01$, and the fixed-point separation, $x_*=1.22\pm0.05$, agree with the physical results within their uncertainties. The PRS momentum parameter, $k=0.88\pm0.02$, is slightly larger than the physical one, reflecting the slightly higher central value of the velocity, while the energy-loss parameter, $c=0.39\pm0.08$, is compatible with it. This PRS calibration agrees with the radiation-era values of Ref.~\cite{Leite_2011}, $k=0.8\pm0.1$ and $c=0.7\pm0.3$, and our $x_*$ agrees with the radiation-era scaling values of previous PRS simulations, $L/t\simeq1.14$--$1.28$~\cite{Leite_2011,Leite:2012vn,Martins:2016ois}, whose velocities are, however, lower than ours. In practice, avoiding the core growth stage allows the PRS simulations to enter the scaling regime $65\pm48$ units of conformal time earlier than the physical ones, consistent with the duration of the core growth stage.

Finally, we tested the dependence on the initial conditions by evolving
vacuum initial conditions with an infrared momentum cutoff, as used in
previous studies~\cite{Dankovsky:2024zvs}, under the PRS equations of
motion. These initial conditions produce a network more than five times
denser than the scaling one, which then relaxes towards scaling from
above. By the end of the simulations the RMS velocity is compatible with
the PRS scaling value, but the area parameter is still
decreasing and remains about $16\%$ above it, consistent with a slow relaxation towards the value $\mathcal{A}\simeq0.85$ reported for these initial conditions~\cite{Dankovsky:2024zvs,Dankovsky:2026kjj}. Although the scaling
solution acts as an attractor, configurations that start far from it may
therefore require more dynamical range than is numerically available.
Initial conditions closer to the scaling solution, such as those used in
this work, are better suited to measuring the asymptotic regime, and an
apparent lack of scaling in a simulation may reflect insufficient
dynamical range rather than a breakdown of the scaling hypothesis.

Overall, our results provide a consistent characterization of the scaling solution and its fixed point for domain wall networks, together with a systematic assessment of the numerical choices that affect the approach to scaling. The physical simulations establish the reference scaling behavior, while the comparison with alternative diffusion times, velocity estimators, and numerical prescriptions provides checks of its robustness. We have shown that the PRS approximation reproduces the large-scale scaling solution and substantially increases the available dynamical range, while its limitations must be taken into account when considering transient evolution. These results provide a validated numerical framework for future studies of domain wall networks, particularly for investigating phenomena that occur after the scaling regime has been established, including the subsequent evolution and decay of unstable domain walls and their associated cosmological signatures \cite{Larsson:1996sp,Coulson:1995nv,Correia:2014kqa,Correia:2018tty,Krajewski:2021jje,Babichev:2025stm,Winckler:2025hbc,Dankovsky:2024ipq}.

\section{ACKNOWLEDGMENTS}

We thank Carlos Martins and José Ricardo Correia for useful discussions and comments. We thank the support of the University of the Basque Country (EHU) and the EHU Quantum Center. We acknowledge support from Eusko Jaurlaritza IT1977-26 and by the PID2024-156016NB-I00 grant funded by MCIN/AEI/10.13039/501100011033/ and by ERDF. The numerical simulations were carried out using the Hyperion cluster at DIPC and the Solaris cluster at EHU. In particular, JEL gratefully acknowledges the support from the University of the Basque Country grant PIF24/27.
\bibliographystyle{unsrt}
\bibliography{bibliography}

\end{document}